\documentclass[aps,prb,reprint,longbibliography,amsmath,amssymb,floatfix]{revtex4-2}
\usepackage[T1]{fontenc}
\usepackage{lmodern}
\usepackage{graphicx,bm,booktabs}
\usepackage[colorlinks=true,linkcolor=blue,citecolor=blue,urlcolor=blue]{hyperref}
\newcommand{\dK}{\Delta K}
\newcommand{\ET}{\bm E_T}

\newcommand{\RT}{\mathsf R}
\newcommand{\bz}{\int_{\mathrm{BZ}}\!\frac{d^2\kappa}{(2\pi)^2}}
\hypersetup{pdftitle={Lifetime thresholds for reversing the magnon spin Seebeck response in a model of MnPS3},pdfauthor={Jyotirmoy Sau}}
\begin{document}
\lefthyphenmin=3\relax
\righthyphenmin=3\relax
\title{Lifetime thresholds for reversing the magnon spin Seebeck response in a model of MnPS\texorpdfstring{$_3$}{3}}
\author{Jyotirmoy Sau}
\email{jyotirmoy.sau@physics.uu.se}
\affiliation{Department of Physics and Astronomy, Uppsala University, Uppsala, Sweden}
\begin{abstract}
Magnons carrying opposite spins can reverse a thermal spin current when their contributions exchange dominance. How much energy dependence in the magnon transport time is required for such a reversal? The criterion derived here applies to the part of the bulk spin Seebeck response that changes sign when two sublattice anisotropies are interchanged in a fixed magnetic domain. At zero field, rigid shifts of the spin-wave energies give a definite sign if each mode retains its transport time. For a common transport time that follows the shifted energy, the velocity-weighted parent spectrum gives an exact minimum lifetime contrast for cancellation. A separate bound on the logarithmic slope excludes reversal for slowly varying lifetimes. For a trial splitting of $4~\mu$eV on the neutron-derived MnPS$_3$ band, cancellation at 33 K requires a lifetime contrast of at least 14.0. For a twentyfold contrast, an optimal profile reaches zero at 27.7 K. A Gaussian centered at 10 meV with width 1 meV reaches zero at 32.7 K. At 33 K, halving the peak width to 0.5 meV excludes reversal at that contrast for every in-band peak center. The associated motional electric polarization tracks the same bulk spin flux. The MnPS$_3$ calculation specifies lifetime information needed to test the mechanism in a film.
\end{abstract}
\maketitle

\section{Introduction}

A temperature gradient can drive two magnons towards the same cold edge while they carry opposite spin angular momenta. Their contributions to heat flow add, but their contributions to spin flow can cancel. The sign of the spin Seebeck response therefore reveals which modes carry more spin over the distance they travel before scattering relaxes their drift. The energy of a mode determines its thermal population. Its group velocity and transport time determine how effectively that population carries spin. These three quantities need not favor the same branch.

Sign changes caused by competition between magnon branches are well established. In gadolinium iron garnet, the relative contributions of oppositely polarized modes and their coupling to a metal contact explain temperature-dependent sign changes~\cite{Gepraegs2016}. Cahaya analyzed spin-current compensation from competing magnon modes in ferrimagnets~\cite{Cahaya2025}. For an easy-axis antiferromagnet, Reitz \emph{et al.} described how the spin Seebeck signal changes across the field-induced spin-flop transition~\cite{Reitz2020}. Unequal single-ion anisotropies can also split opposite-spin modes, and switching the N\'eel domain can reverse spin-current generation~\cite{Lee2025}. Together these results motivate a quantitative question. Given the dispersion in one ordered domain, can a bulk reversal be ruled out even when the absolute transport times are unknown?

\begin{figure*}[t]
\centering\includegraphics[width=\textwidth]{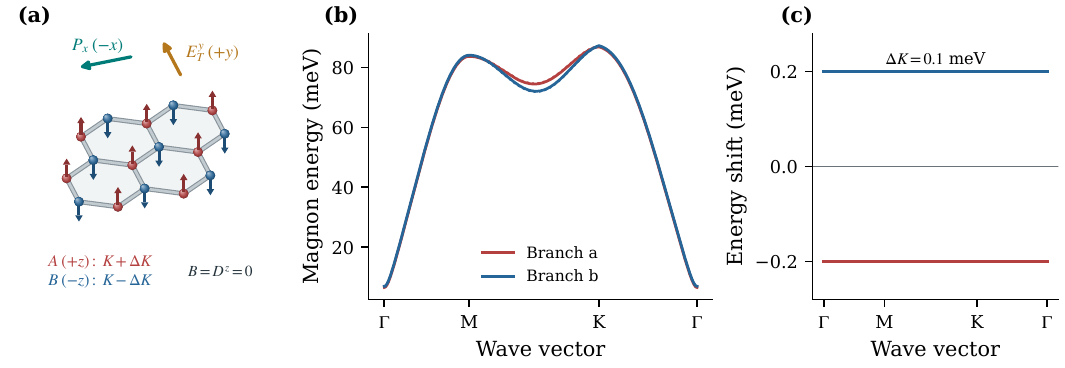}
\caption{Rigid energy shifts under sublattice imbalance. (a) Ordered moments, thermal drive along $y$, and direction of the transverse polarization component $P_x$ for a common transport time. (b) Parent bands (dotted) and bands at $\dK=0.1$ meV (solid) in the reference layer. (c) Subtracting the parent energies leaves constant shifts of $-0.2$ and $+0.2$ meV. The slopes of the dispersions, and hence the velocities entering the current, are preserved.}
\label{fig:model}
\end{figure*}

A collinear honeycomb layer permits a simple comparison at zero applied field. Keep the magnetic domain, exchange constants, and mean anisotropy fixed, and interchange the anisotropies of the two sites. Each spin-wave branch shifts rigidly in energy. Following one mode through this operation leaves its group velocity unchanged, so any change in its current can be traced to its population and to the relaxation of its drift. Taking half the difference between the two site assignments isolates the part of the current with this symmetry. An actual comparison between two films would require independent evidence that their parameters and domains realize this operation.

There is also an electrical way to describe the same population drift. A moving magnetic moment carries a motional electric dipole~\cite{Meier2003,To2025}. For a common gyromagnetic ratio, summing those dipoles gives a sheet polarization proportional to a rotated spin current. The two signals thus have the same zero in the geometry considered here. This connection distinguishes the present calculation from a current of electric dipoles~\cite{SarkarAgarwal2026} and from the orbital magnon Nernst response~\cite{Go2024}. It also fixes what can be inferred from an electrical charge estimate.

The analysis first establishes the lifetime conditions for a reversal in a honeycomb model with inequivalent transport axes. Applying the same conditions to a neutron-derived MnPS$_3$ band provides a material test with equivalent in-plane axes. Varying both the position and the width of a trial lifetime enhancement identifies which conclusions follow from the measured band and which require information about scattering.

\section{Model and methods}\label{sec:model}

Consider a single honeycomb sheet ordered along $z$, with sublattice $A$ up and $B$ down. The exchange part of the reference Hamiltonian~\cite{SarkarAgarwal2026} contains a nearest-neighbor interaction $J$ and direction-dependent second-neighbor interactions $J_{ij,\ell}$ on sublattice $\ell$. The site anisotropy contributes
\begin{equation}
 H_K=\sum_{i\in A}(K+\dK)(S_i^z)^2+
     \sum_{i\in B}(K-\dK)(S_i^z)^2 .
\end{equation}
Here $K<0$ favors the ordered axis. The ordered state is assumed stable in both assignments. The applied field and Dzyaloshinskii--Moriya interaction vanish. Linear spin-wave theory gives two positive-energy modes, $n=a,b$, with opposite moment signs $q_a=-1$ and $q_b=+1$ in the convention of Fig.~\ref{fig:model}. If $\varepsilon_{n0}$ is the energy at equal site anisotropies, their energies are
\begin{equation}
 \varepsilon_n(\bm\kappa;h)=\varepsilon_{n0}(\bm\kappa)+q_n h,
 \qquad h=2S\dK .\label{eq:shift}
\end{equation}
The anisotropy difference enters each conserved-spin block as a momentum-independent scalar. It therefore changes neither the eigenvector nor the group velocity. Directional exchange can separate the two parent energies away from the zone center even at $h=0$. Equation~(\ref{eq:shift}) does not require the branches to be degenerate there.

Figure~\ref{fig:model} illustrates the comparison for $S=1$, $J=12.4$ meV, a second-neighbor exchange scale of $-5.48$ meV with directional variation $0.8$ meV, and $K=-0.3$ meV. At $\Gamma$ the common parent energy is 6.7082 meV. For $\dK=0.1$ meV, the lower gap becomes 6.5082 meV. Panel (c) verifies that the same shift applies where the magnons propagate rapidly as at the band minimum. The material calculation below uses a separate MnPS$_3$ neutron fit.

Linearizing the stationary Boltzmann equation about a Bose distribution at zero magnon chemical potential gives the transport coefficients~\cite{Cornelissen2016,Nakata2021}. Smooth lifetime profiles are integrated directly on periodic momentum meshes. In the reference layer the default $240^2$ grid is checked against $480^2$. The sharp optimum requires summing the states at each energy before separating the positive and negative spectral weights. Two independent evaluations use a $960^2$ triangle integration and a $1440^2$ integration of the band curvature over shifted energy shells. The spread in the reference thresholds is below $0.021\%$ over the temperatures tested. For MnPS$_3$, the independent direct sums on unshifted $360^2$ and shifted $720^2$ meshes also check the energy-window scan. The bond conventions, operator derivation, convergence tests, and material inputs are given in the Supplemental Material (SM)~\cite{Supplemental}.

\section{Bulk spin transport and the motional polarization}
Let $q_n=\pm1$ denote the sign of the magnetic moment carried by branch $n$ along the ordered axis $z$. A weak thermal drive $\ET=-\nabla T/T$ changes its Bose occupation by $\delta n_n=\tau_n(\bm v_n\!\cdot\!\ET)F_T(\varepsilon_n)$, where $\tau_n>0$ is the transport time and $F_T(E)=T(\partial_T n_B)_E$. The sheet flux of magnetic moment is therefore
\begin{equation}
 \bm J^{\mu_z}=g\mu_B\sum_n\int_{\mathrm{BZ}}\!\frac{d^2 k}{(2\pi)^2}\,
 q_n\bm v_n\delta n_n .
 \label{eq:momentflux}
\end{equation}
For a common $g$ factor and conserved $z$ spin, this flux equals the sheet current of spin angular momentum multiplied by the signed gyromagnetic ratio. Using the moment to label each branch fixes the polarity convention. With $\RT(v_x,v_y)=(v_y,-v_x)$, the motional dipole of one magnon is $(g\mu_B q_n/c^2)\RT\bm v_n$~\cite{To2025}. Summing these dipoles gives the bulk identity
\begin{equation}
 \bm P^{2D}=c^{-2}\RT\bm J^{\mu_z}.
 \label{eq:momentidentity}
\end{equation}
For a drive along $y$, $P_x^{2D}=J_y^{\mu_z}/c^2$. Thus the zeros of the transverse dipole density coincide with those of the longitudinal spin flux. This conclusion concerns the drift contribution of the spin magnetic moment in this collinear model.

The comparison of the two site assignments is made at fixed domain and temperature. Define $\bm J^{\mu_z}_{\rm odd}=[\bm J^{\mu_z}(h)-\bm J^{\mu_z}(-h)]/2$, and write $\tau_n=\tau_0 w_n$ with $\tau_0>0$. For a drive along $\bm e$, the reduced longitudinal coefficient $K_e$ is defined by
\begin{equation}
 \bm e\cdot\bm J^{\mu_z}_{\rm odd}
 =\frac{g\mu_B\tau_0}{\hbar^2}|\ET|K_e .
 \label{eq:oddflux}
\end{equation}
The corresponding transverse projection is $\bm P^{2D}_{\rm odd}\!\cdot\RT\bm e=(\bm e\cdot\bm J^{\mu_z}_{\rm odd})/c^2$. With $\bm\kappa=a\bm k$ and $\bm u_n=\nabla_\kappa\varepsilon_{n0}$, $K_e$ has units of energy squared. The factors of lattice spacing from the two velocities cancel the inverse area from the integration measure.

\begin{figure*}[t]
\centering\includegraphics[width=\textwidth]{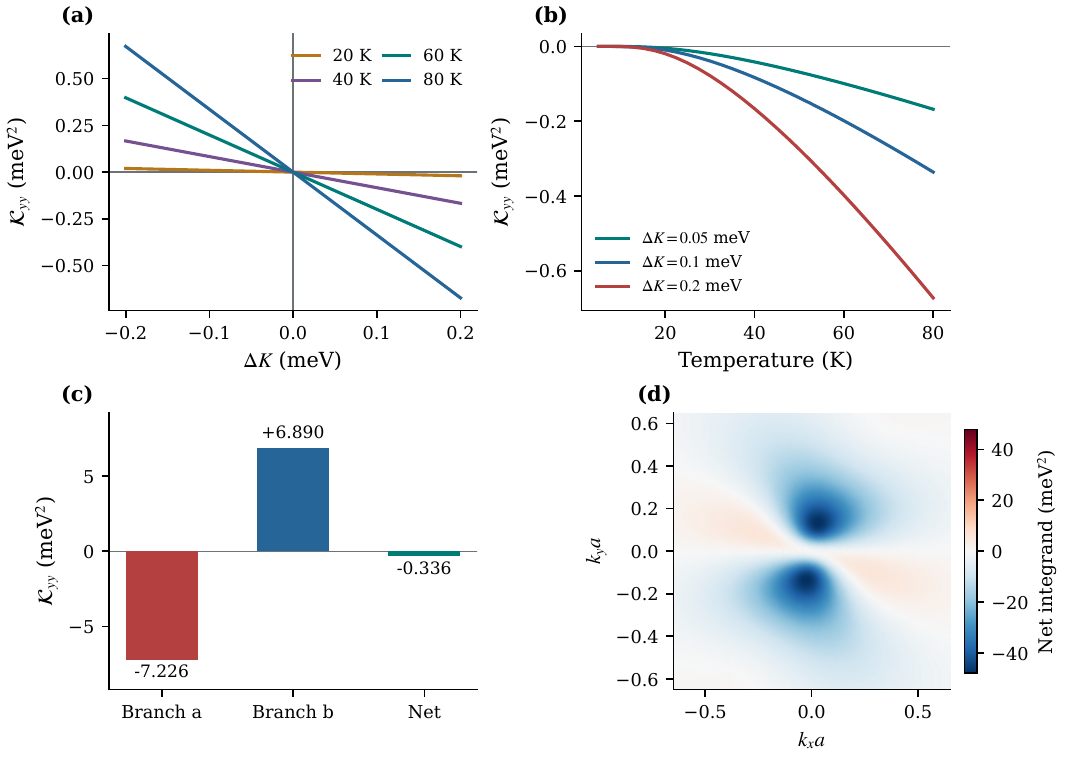}
\caption{Population-driven response of the reference layer for a common transport time. (a,b) The $yy$ coefficient changes sign under the site interchange and grows in magnitude on warming at positive imbalance. (c) The two signed branch integrals nearly cancel at 80 K and $\dK=0.1$ meV. (d) Local contributions near $\Gamma$ have both signs. The velocity vanishes at the zone center itself. The plotted $yy$ coefficient equals its imbalance-odd part for the parameters shown.}
\label{fig:population}
\end{figure*}

\section{When can the odd spin Seebeck coefficient reverse?}
The rigid shifts $\varepsilon_n=\varepsilon_{n0}+q_n h$ leave the velocities unchanged. Consider $h>0$ smaller than the minimum parent energy, so both assignments remain stable. If a mode keeps its own transport time when the anisotropies are interchanged, it contributes to $K_e$ in proportion to
\begin{equation}
 (\bm e\cdot\bm u_n)^2 w_n
 [F_T(\varepsilon_{n0}+h)-F_T(\varepsilon_{n0}-h)] .
 \label{eq:fixedmode}
\end{equation}
Here the branch sign from the transported moment cancels the sign associated with exchanging the two energies. For $x=E/(k_BT)>0$, $F_T(E)=x/[4\sinh^2(x/2)]$ decreases with energy. Every propagating mode thus contributes with the same negative sign for any $T>0$. The fixed times may differ between branches and momenta and may vary with temperature, provided that each takes the same value in the two assignments at the temperature being compared. This sign theorem applies to the odd part. A contribution common to both assignments can remain in the full current.

A different situation arises if the transport time follows the \emph{shifted energy}. Suppose both branches have the same energy-dependent law $\tau(E)=\tau_0w(E)>0$ at the temperature considered. The parent spectrum enters through
\begin{equation}
 D_e(E)=\tfrac12\sum_n\bz (\bm e\cdot\bm u_n)^2\delta(E-\varepsilon_{n0}).
 \label{eq:D}
\end{equation}
The square gives modes with a large velocity along the drive a larger weight. Extending $D_e$ by zero outside the parent band and putting $G(E)=w(E)F_T(E)$ gives two equivalent energy sums,
\begin{align}
 K_e[w]&=\int dE\,D_e(E)[G(E+h)-G(E-h)] \nonumber\\
       &=\int dE\,w(E)B_e(E), \label{eq:B}\\
 B_e(E)&=F_T(E)[D_e(E-h)-D_e(E+h)].\nonumber
\end{align}
The first follows the same mode under the two shifts. The second groups the modes by the energy at which their transport time is evaluated. If the directional transport density falls with energy across the shift, $B_e>0$ and extending the lifetime there favors reversal.

These two forms address different questions about the unknown transport time. The first gives a local test that requires no small-splitting expansion. A positive contribution from a parent energy $E$ requires
\begin{equation}
 \frac{w(E+h)}{w(E-h)}>\frac{F_T(E-h)}{F_T(E+h)} .
 \label{eq:localratio}
\end{equation}
If this inequality fails wherever $D_e>0$, the odd current cannot become positive. Its satisfaction on part of the band identifies candidates for reversal. The integral in Eq.~(\ref{eq:B}) still decides the sign. The minimum logarithmic slope that a trial time must exceed somewhere on these energy pairs can be read from the Bose factor alone. Define
\begin{equation}
 s_F(E;h,T)=\frac{\ln[F_T(E-h)/F_T(E+h)]}{2h} .
 \label{eq:secant}
\end{equation}
If every lifetime secant $\ln[w(E+h)/w(E-h)]/(2h)$ is at most $\inf_{D_e(E)>0}s_F(E;h,T)$, then $K_e\le0$. A convenient dispersion-independent version follows for a smooth profile. The thermal secant is the average of $-d\ln F_T/dE=[\coth(x/2)-1/x]/(k_BT)$ over $(E-h,E+h)$. The function in square brackets has a unique positive minimum $c_*=0.77145$ at $x_*=2.98287$, the positive root of $\sinh(x_*/2)=x_*/\sqrt{2}$. Thus a sufficient condition for preserving the sign is
\begin{equation}
 \sup_E\frac{d\ln w(E)}{dE}\leq\frac{c_*}{k_BT}
 \quad\Longrightarrow\quad K_e\leq0 ,
 \label{eq:slope}
\end{equation}
where the supremum covers the intervals between shifted energies of the propagating states. This exclusion test holds at finite splitting for any stable parent band. Above this bound, Eq.~(\ref{eq:localratio}) tests individual energy pairs and Eq.~(\ref{eq:B}) determines the net sign.

\begin{figure*}[t]
\centering\includegraphics[width=\textwidth]{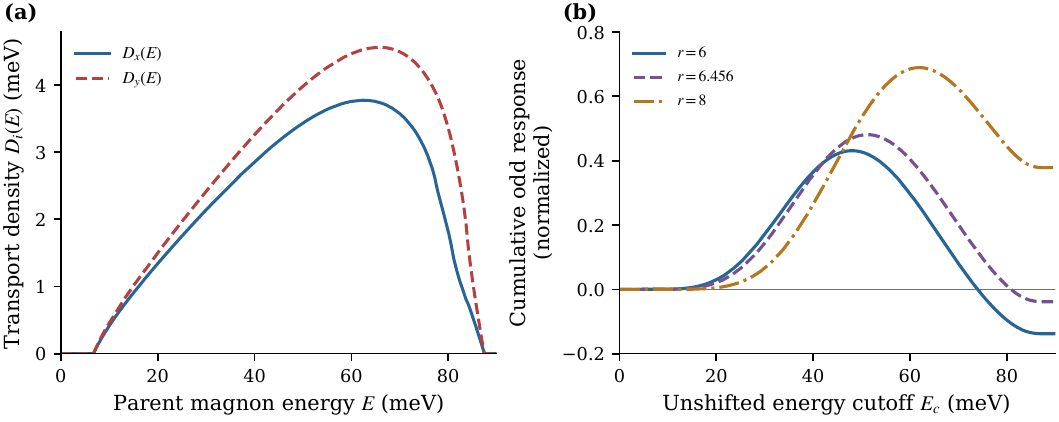}
\caption{Where the current acquires its sign. (a) Directional transport densities of the parent band. Their peaks occur at different energies for motion along $x$ and $y$. (b) Cumulative odd coefficient along $y$ at 80 K for $w(E)=(E/10~\mathrm{meV})^r$, normalized by the integrated absolute spectral contributions for each curve. Only the right endpoint includes the full band and determines the sign.}
\label{fig:spectral}
\end{figure*}

The second form of Eq.~(\ref{eq:B}) yields a global test even when the shape of the lifetime profile is unknown. Write $B_e^+=\max(B_e,0)$ and $B_e^-=\max(-B_e,0)$, and let $A_e^\pm=\int dE\,B_e^\pm$. Absorb the shortest time into $\tau_0$, so $1\le w(E)\le R$. Assigning the longest allowed time to $B_e>0$ and the shortest to $B_e<0$ gives the largest possible response, $R A_e^+-A_e^-$. Reversing the assignments gives the smallest, $A_e^+-R A_e^-$. Hence the minimum contrast for cancellation is
\begin{equation}
 R_e^{\rm opt}=A_e^-/A_e^+ .
 \label{eq:crit}
\end{equation}
For a propagating direction $K_e[1]<0$, so $R_e^{\rm opt}>1$ whenever $A_e^+>0$. A positive response is attainable precisely when $R>R_e^{\rm opt}$. Equality permits cancellation, and $A_e^+=0$ rules out reversal for every finite contrast. This optimum is exact over all bounded measurable profiles at a given temperature and direction. A particular scattering law can require a larger contrast or preserve the original sign at every contrast.

An independent estimate of the transport times can sharpen this test. If it supplies pointwise envelopes $w_{\rm lo}(E)\le w(E)\le w_{\rm hi}(E)$ over the contributing energies, the same optimization yields
\begin{align}
 K_{e,\min}&=\int dE\,[w_{\rm lo}B_e^+-w_{\rm hi}B_e^-], \nonumber\\
 K_{e,\max}&=\int dE\,[w_{\rm hi}B_e^+-w_{\rm lo}B_e^-].\label{eq:envelope}
\end{align}
A positive lower bound establishes reversal for every allowed profile. A negative upper bound excludes it. The two endpoints are attainable if values within the envelopes may be chosen independently at different energies. If a microscopic scattering law correlates those values, the interval remains a conservative bound.

\section{How the bounds appear in a honeycomb band}\label{sec:benchmark}

The fixed-time rule determines the sign even when the cancellation in the full current is strong. Figure~\ref{fig:population}(a,b) shows that the common-time coefficient $K_y$ changes from $-0.00978$ meV$^2$ at 20 K to $-0.33611$ meV$^2$ at 80 K for $\dK=0.1$ meV. At 80 K the two branch integrals for the positive-imbalance assignment are $-7.22601$ and $+6.88989$ meV$^2$. Only 2.38\% of their summed magnitudes survives [Fig.~\ref{fig:population}(c)]. The momentum map in panel (d) explains why the most populated mode need not carry the largest current. Magnons at the band minimum have zero velocity, whereas nearby states move and can give large, competing contributions. The sign rule operates on the difference between site assignments, even when the local full current takes both signs.

Figure~\ref{fig:spectral}(a) gives the spectral origin of this competition. The velocity-weighted transport density peaks at 62.5 meV along $x$ and 65.8 meV along $y$. For a small positive shift and smooth $D_e$, Eq.~(\ref{eq:B}) gives $B_e\simeq-2h F_T\,dD_e/dE$. Increasing the transport time on a falling part of $D_e$ therefore gives positive weight. A two-dimensional parabolic minimum extended to arbitrarily high energy misses this effect because its directional transport density increases with energy. The upper part of a finite band supplies a falling interval, but its contribution depends on how many magnons reach it at the temperature of interest. Figure~\ref{fig:spectral}(b) illustrates this point for a power-law time. The cumulative $y$ response changes as successive energies enter the integral. The full-band value stays negative at $r=6$ and $6.456$ and becomes positive at $r=8$.

\begin{figure*}[t]
\centering\includegraphics[width=\textwidth]{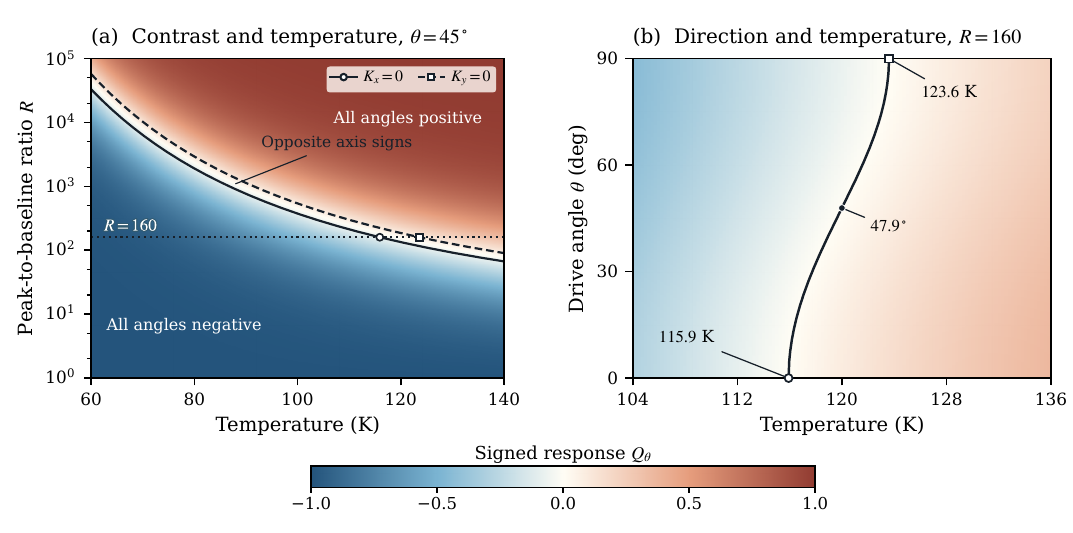}
\caption{Sign diagram of the anisotropic reference layer for the window in Table~\ref{tab:crit}. Color is the signed balance $Q_\theta$ defined in the text, with blue and red indicating opposite signs. (a) The color shows a $45^\circ$ drive. The solid and dashed lines mark the separate zeros of $K_x$ and $K_y$. (b) At $R=160$, the black curve traces the drive angle with zero longitudinal spin response. This is also the zero of the transverse polarization.}
\label{fig:regimes}
\end{figure*}

To compare the sharp optimum with a smooth scattering profile, consider a lifetime enhancement of width $\sigma$ centered at $E_f$,
\begin{equation}
 w(E)=1+(R-1)b(E),\quad
 b(E)=\exp[-(E-E_f)^2/(2\sigma^2)] .
 \label{eq:gauss}
\end{equation}
Here $R$ denotes peak time divided by the baseline time. Linearity gives $K_i[w]=K_i[1]+(R-1)K_i[b]$. If $K_i[b]>0$, the zero is at $R_i^{\rm G}=1-K_i[1]/K_i[b]$. If $K_i[b]\leq0$, increasing the peak never produces a positive coefficient. This last case can occur even for a very long peak lifetime.

\begin{table}[t]
\caption{Lifetime contrast for zero imbalance-odd spin current in the anisotropic reference layer. The optimum is over all bounded profiles. The Gaussian has $E_f=76$ meV and $\sigma=6$ meV. Both calculations use $\dK=0.1$ meV.}
\label{tab:crit}
\begin{ruledtabular}\begin{tabular}{crrrr}
&\multicolumn{2}{c}{Optimum}&\multicolumn{2}{c}{Gaussian}\\
$T$ (K)&$x$&$y$&$x$&$y$\\ \hline
80&$1.34\times10^3$&$1.86\times10^3$&1905&2924\\
120&96.0&114&134.1&185.9\\
\end{tabular}\end{ruledtabular}
\end{table}

The difference between the two kinds of threshold is visible in Table~\ref{tab:crit}. At 80 K even a hundredfold contrast is insufficient along either axis, however the available times are distributed in energy. At 120 K the high-energy states have gained thermal weight. The optimal ratio falls to 96.0 along $x$, but a Gaussian on the falling part of the band needs 134.1. Along $y$ the same Gaussian needs 185.9. Moving the peak to 40 meV at the original width actually reinforces the common-time sign along both axes at both temperatures. Thus the overall range of lifetimes cannot, by itself, diagnose a reversal.

\begin{figure*}[t]
\centering\includegraphics[width=\textwidth]{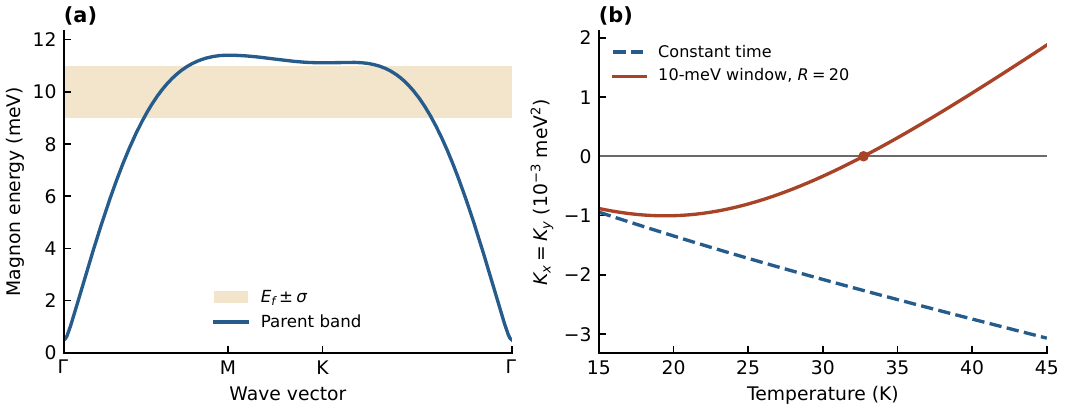}
\caption{MnPS$_3$ model with a neutron-derived parent dispersion~\cite{Wildes1998}. (a) The shaded interval shows the trial lifetime peak at $10\pm1$ meV on the fitted band. (b) With imposed shifts of $\pm0.002$ meV, a common constant time keeps both in-plane coefficients negative. A Gaussian enhancement with $R=20$ produces a common zero at 32.7 K. Only the parent dispersion is fixed by the neutron fit.}
\label{fig:mnps}
\end{figure*}

An angular test brings these distinct thresholds into one measurement geometry. Reflection symmetry of the odd tensor for a common energy law gives
\begin{equation}
 K_\theta=K_x\cos^2\theta+K_y\sin^2\theta ,
 \label{eq:angle}
\end{equation}
where $\theta$ is measured from $x$. To display cancellation independently of the absolute time, Fig.~\ref{fig:regimes} plots $Q_\theta=K_\theta[w]/(|K_\theta[1]|+(R-1)|K_\theta[b]|)$. In panel (a), increasing $R$ at 120 K first reverses the $x$ projection and then the $y$ projection. The diagonal changes sign between them at $R=157.4$. Panel (b) follows a single profile with $R=160$ as the drive rotates. At 120 K, $K_x=+0.10964$ and $K_y=-0.08951$ meV$^2$, so the longitudinal spin flux vanishes at $\tan^2\theta=-K_x/K_y$, or $47.9^\circ$. A component perpendicular to the drive survives. The zero sweeps between the axes from 115.9 to 123.6 K, provided collinear order persists. Suppressing the directional exchange makes the thresholds coincide ($R=152.67$ at 120 K) and removes the angular window. The colored regions thus distinguish signs of the transport coefficient within one magnetic state.

\section{What the measured MnPS\texorpdfstring{$_3$}{3} dispersion constrains}\label{sec:materials}

MnPS$_3$ provides a way to ask the same lifetime question on an experimentally established energy scale. Its bulk Mn sites are equivalent in the parent model, and its N\'eel temperature is about 78 K. Neutron measurements give a low-temperature magnon gap near 0.5 meV and a band extending to about 11.5 meV~\cite{Wildes1998}. Figure~\ref{fig:mnps}(a) uses the in-plane fit with $S=5/2$ and first-, second-, and third-neighbor exchanges $(1.54,0.14,0.36)$ meV, in the convention of SM Sec.~S6. Its calculated energies span 0.495--11.40 meV. The three equivalent in-plane directions enforce $K_x=K_y$, so the directional sign difference in Fig.~\ref{fig:regimes} belongs to the anisotropic reference layer.

\begin{figure*}[t]
\centering\includegraphics[width=\textwidth]{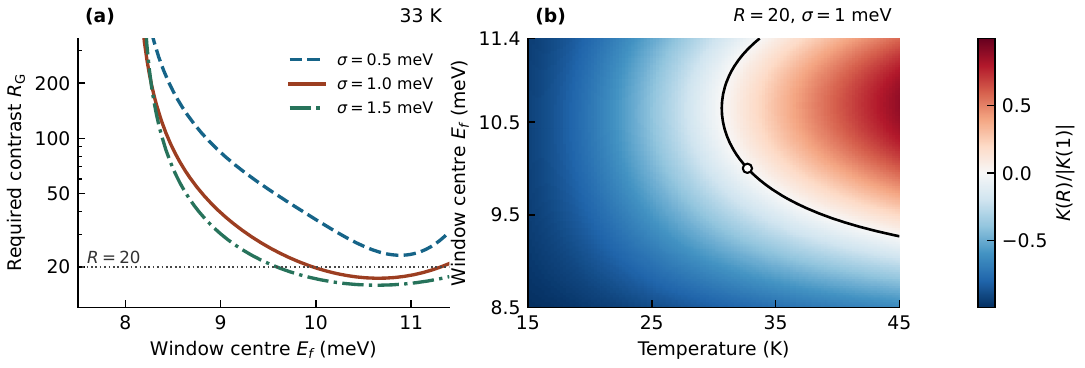}
\caption{Sensitivity to the position and width of the lifetime peak on the neutron-derived MnPS$_3$ band. (a) Gaussian contrast required to reach zero at 33 K as the peak center moves through the upper band. For $\sigma=0.5$ meV the minimum exceeds the horizontal $R=20$ line. (b) At $R=20$ and $\sigma=1$ meV the color shows $K(R)/|K(1)|$. Blue and red indicate the original and reversed signs, respectively. The black curve marks zero current, and the open circle uses the window of Fig.~\ref{fig:mnps}.}
\label{fig:window}
\end{figure*}

To represent inequivalent sites, the two branches of the fitted band are given opposite shifts of $\pm0.002$ meV. The comparison assignment reverses both shifts. This $4~\mu$eV separation is a model input. The first calculation uses a Gaussian with $E_f=10$ meV and $\sigma=1$ meV to select upper-band magnons. At 20 K it takes a peak-to-baseline ratio of 75.8 to cancel the population-driven response. By 40 K the threshold has fallen to 14.7. For $R=20$, Fig.~\ref{fig:mnps}(b) gives $K_x=K_y=-1.00\times10^{-3}$ meV$^2$ at 20 K and $+1.07\times10^{-3}$ meV$^2$ at 40 K. The zero at 32.7 K belongs to this specified scattering profile. The harmonic spin reduction there is $0.201S$, which also motivates checking the dispersion of a particular film at the temperatures of interest.

\begin{table}[t]
\caption{MnPS$_3$-based band with shifts of $\pm0.002$ meV. $R^{\rm opt}$ is the least contrast giving zero for any allowed common energy profile, and $R^{\rm G}$ gives zero for the 10-meV Gaussian with $\sigma=1$ meV. The last column is the minimum thermal logarithmic secant in Eq.~(\ref{eq:secant}) on the fitted band.}
\label{tab:mnthreshold}
\begin{ruledtabular}\begin{tabular}{crrc}
$T$ (K)&$R^{\rm opt}$&$R^{\rm G}$&$\min s_F$ (meV$^{-1}$)\\ \hline
20&53.7&75.8&0.448\\
33&14.0&19.7&0.271\\
40&10.5&14.7&0.224\\
\end{tabular}\end{ruledtabular}
\end{table}

The fitted band also fixes a threshold without choosing a lifetime peak. Table~\ref{tab:mnthreshold} compares that optimum with the Gaussian result. At 33 K, even the most favorable assignment needs a longest-to-shortest transport time ratio of about 14.0. In the numerical spectrum the kernel $B_e(E)$ changes from negative to positive near a final energy of 8.06 meV. The optimal profile therefore gives the upper part of the band the longest allowed time. An independent upper limit below the contrast in Table~\ref{tab:mnthreshold} would exclude the entire class of common energy-dependent times at the corresponding temperature. A ratio above it allows reversal for some profiles, but the specified Gaussian first reaches zero at 19.7. At 20 K the optimum itself is already about 54. At this temperature so few upper-band magnons are thermally excited that rearranging a twentyfold range of lifetimes cannot cancel the current. Following this optimal contrast with temperature gives a further test. For a maximum ratio of 20, the first possible cancellation on warming from 20 K occurs at 27.7 K. The 10-meV Gaussian needs another 5 K to reach the same balance. Independent integrations of the velocity weights and the band curvature agree at the precision quoted in Table~\ref{tab:mnthreshold} (SM Sec.~S6).

How accurately would the lifetime window have to be known to interpret that zero? Figure~\ref{fig:window}(a) moves the peak along the same band at 33 K. At $E_f=10$ meV the required ratio is 19.70 for $\sigma=1$ meV and 36.10 for $\sigma=0.5$ meV. Moving the narrower peak to its most favorable in-band center lowers its threshold only to 23.09. A twentyfold enhancement is therefore insufficient anywhere in the band at that width. For the 1-meV width the most favorable center is 10.66 meV, where the threshold is 17.31. The same twentyfold enhancement produces a positive coefficient only for centers between 9.962 and 11.316 meV. Figure~\ref{fig:window}(b) shows the related temperature dependence. Moving the center from 9.5 to 10.0 to 10.5 meV changes the crossing from 38.78 to 32.73 to 30.75 K. Changing the scattering law within a single measured dispersion can thus move the zero by several kelvins or remove it at the chosen temperature.

The local slope test explains why the position of this peak matters. At 33 K Eq.~(\ref{eq:slope}) gives $0.271$ meV$^{-1}$. If the logarithm of the transport time rises everywhere more slowly than this, reversal is excluded independently of the trial Gaussian. The minimum \emph{finite-shift} thermal secant on the fitted band is also $0.271$ meV$^{-1}$ to this precision, near 8.48 meV. For the 10-meV peak with $R=20$ and $\sigma=1$ meV, evaluating Eq.~(\ref{eq:localratio}) places the parent states that contribute positively between 6.74 and 9.71 meV. On this rising flank an upward shift gains enough lifetime to overcome its smaller thermal weight. At the peak center the two shifted times are equal, so the population effect still favors the original sign. A long lifetime at one energy is consequently much less informative than a profile across the propagating states.

\section{Material tests and experimental readout}\label{sec:discussion}

Two material inputs would turn Fig.~\ref{fig:window} into a test of a particular film. The first is a site-dependent splitting with the symmetry in Eq.~(\ref{eq:shift}). Bulk spin-echo measurements have detected momentum-dependent dipolar fine structure, including reported splittings of 64 and 39.4 $\mu$eV near two zone boundaries~\cite{Hicks2019,Wildes2021}. These bulk doublets have a different momentum dependence from the imposed registry-odd shift. Dipolar interactions can also mix the opposite-spin modes. Applying the criterion to a film therefore requires verifying that the modes carrying appreciable current retain approximately definite spin along the ordered axis. Calculated electronic bands in MnPS$_3$/transition-metal dichalcogenide heterostructures show that stacking can distinguish the sites~\cite{Wrzos2026}. A material test would require the site anisotropies, parent dispersions, and domain orientations in the actual pair of registries. Domain imaging is possible in thin MnPS$_3$~\cite{Ni2021}. An independent example of measured site inequivalence, Mn$_2$Mo$_3$O$_8$, is discussed in SM Sec.~S6 together with the additional branches needed for its transport calculation~\cite{Szaller2020,Liao2025,Schilberth2026}.

The second input is the time for magnons at each energy to lose directed motion. Nonlocal experiments report spin relaxation lengths of about 1--4 $\mu$m across a range of MnPS$_3$ flake thicknesses~\cite{Xing2019}. Those lengths average over the excited modes and do not determine their lifetime contrast near 10 meV. A narrow neutron or optical line can identify a slowly decaying excitation, but scattering through a small angle can broaden a line while retaining most of the forward drift. A calculation of the transport collision operator, or transport data that independently bound its energy dependence, would allow Eqs.~(\ref{eq:secant}) and (\ref{eq:envelope}) to exclude or support a reversal. Fitting a single crossing temperature cannot by itself determine these inputs.

The edge-charge estimate clarifies the role of the electric polarization. For a uniform sheet with a straight edge parallel to the applied gradient, the unscreened bound charge is the normal sheet polarization integrated along the edge. For a fixed small end-to-end temperature difference, the edge length multiplying the polarization cancels the inverse length of the gradient. At the 20-K trial point of Fig.~\ref{fig:mnps}, taking $g=2$, a baseline time of 1 ns, and $|\Delta T|/T=0.01$ gives $|Q_{\rm edge}|=4.78\times10^{-30}$ C per sheet, or $2.98\times10^{-11}$ elementary charges. This estimate offers no practical basis for a direct charge measurement. It does quantify the motional polarization accompanying the calculated spin flux.

Electrical conversion of an injected spin current offers a route to testing spin transport. Its relation to the bulk response depends on spin injection, diffusion, and the detector orientation. For conventional inverse spin Hall conversion the voltage is transverse to both the injected-current direction and its spin polarization. A top contact with injection normal to the plane therefore loses sensitivity when the magnon spins point along that normal. Feringa \emph{et al.} used a permalloy detector sensitive to the out-of-plane polarization in a study of the field-driven spin-flop transition in MnPS$_3$~\cite{Feringa2022}. That experiment illustrates a suitable spin projection. Interpreting a new zero-field experiment would additionally require matched magnetic domains and a calibrated interface transmission. Comparing the parts odd in the temperature gradient and in the two site assignments selects the intended symmetry. A contact whose two branch transmissions vary between the assignments can shift the measured zero even after this subtraction.

\section{Conclusion}

In conclusion, a comparison between two sublattice-anisotropy assignments yields a definite prediction for the sign of the bulk spin Seebeck response in a single collinear domain. If a magnon retains its transport time as its energy shifts, all propagating modes give the same sign to this difference. When the time follows the shifted energy, the measured dispersion can instead be used to calculate the smallest contrast capable of overcoming that population preference. The logarithmic slope bound provides a separate way to exclude reversal from information on scattering. On the MnPS$_3$ parent band with the trial splitting, any common energy law needs a contrast of about 14 to reach zero at 33 K. A twentyfold peak meets this bound, yet reaches reversal only if it places enough lifetime on the modes that carry spin. Halving its width excludes reversal at that temperature for all peak positions in the band. This width dependence specifies an experimental question a dispersion alone cannot answer. Over what energy range, and how rapidly, does the transport lifetime of the spin-carrying magnons increase? The motional polarization shares the current zero, while a test in a real film calls for independent constraints on the splitting and transport times and a spin-sensitive detector with known transmission.

\begin{acknowledgments}
J. S. acknowledges support from Uppsala University.
\end{acknowledgments}

%
\end{document}


\title{Supplemental Material for \textit{Lifetime thresholds for reversing the magnon spin Seebeck response in a model of MnPS\texorpdfstring{$_3$}{\unichar{8323}}}}
\author{Jyotirmoy Sau}
\email{jyotirmoy.sau@physics.uu.se}
\affiliation{Department of Physics and Astronomy, Uppsala University, Uppsala, Sweden}
\maketitle

\section{Methods}\label{sec:methods}

Consider a honeycomb layer with the spins on sites $A$ and $B$ ordered along $+z$ and $-z$, respectively [main-text Fig.~\Mainref{fig:model}(a)]. An antiferromagnetic exchange couples nearest neighbours, and the exchange within each sublattice can vary with bond direction~\cite{SarkarAgarwal2026}. The two sites have a common easy axis and different on-site anisotropies,
\begin{equation}
 H_{\rm an}=\sum_{\ell=A,B}K_\ell\sum_{i\in\ell}(S_i^z)^2,
 \qquad K_{A,B}=K\pm\dK .
 \label{eq:H}
\end{equation}
Interchanging the two anisotropies reverses $\dK$ at fixed mean $K$. The model has zero applied field and zero Dzyaloshinskii--Moriya interaction. In linear spin-wave theory the two magnon branches carry opposite magnetic moments, with signs $q_a=-1$ and $q_b=+1$. Diagonalising the spin-wave Hamiltonian~\cite{Colpa1978} shows that the anisotropy imbalance adds a constant to each conserved spin sector,
\begin{equation}
 \varepsilon_n(\bm\kappa,\dK)=\varepsilon_{n0}(\bm\kappa)+q_n h,
 \qquad h=2S\dK .
 \label{eq:shift}
\end{equation}
Here $S$ is the spin length, $\bm\kappa=a\bm k$ with nearest-neighbour distance $a$, and $\varepsilon_{n0}$ is the energy at $\dK=0$. The shift leaves the band slope $\bm u_n=\nabla_\kappa\varepsilon_{n0}$ and velocity $\bm v_n=a\bm u_n/\hbar$ unchanged. Section~\ref{sec:compactmodel} gives the Hamiltonian, parameters and derivation.

A weak thermal drive $\ET=-\nabla T/T$ changes a mode's occupation by $\delta n_n=\tau_0w_n(\bm v_n\!\cdot\!\ET)F_T(\varepsilon_n)$ in the relaxation-time approximation~\cite{Cornelissen2016,Nakata2021,Streib2019}. The positive time $\tau_0w_n$ measures how long that mode retains its drift. For the Bose occupation $n_B(E)=[\exp(E/k_BT)-1]^{-1}$, the thermal weight is
\begin{equation}
 F_T(E)=T(\partial_T n_B)_E=\frac{E}{k_BT}n_B(E)[1+n_B(E)] .
 \label{eq:weight}
\end{equation}
Each moving magnon contributes a dipole perpendicular to its velocity~\cite{To2025,SarkarAgarwal2026}. Summing those dipoles over the driven populations gives the dipole moment per unit area,
\begin{align}
 \bm P^{2D}&=\frac{g\mu_B\tau_0}{\hbar^2c^2}\,\RT\KT\ET ,
 \label{eq:response}\\
 \KT_{ij}&=\sum_{n=a,b}\bz q_n u_{ni}u_{nj}w_nF_T(\varepsilon_n).
 \label{eq:tensor}
\end{align}
Here $\RT(v_x,v_y)=(v_y,-v_x)$ rotates through $90^\circ$ clockwise. One velocity factor determines the occupation change and the other determines the dipole. The tensor $\KT$ has units of energy squared.

To isolate the contribution due to unequal anisotropies, compare the same domain, temperature and relaxation law at opposite $\dK$. For a drive along the unit vector $\bm e$, define
\begin{align}
 \KT^{\rm odd}&=\tfrac12[\KT(\dK)-\KT(-\dK)],\nonumber\\
 K_e&=\bm e^{\mathsf T}\KT^{\rm odd}\bm e,\qquad
 K_i=\KT^{\rm odd}_{ii}\quad(i=x,y).
 \label{eq:odd}
\end{align}
The sign of $K_e$ is the sign of the longitudinal flux of $z$ magnetic moment, or equivalently of the polarization projected on $\RT\bm e$. For a drive along $+y$, the polarization projection is along $+x$. Sections~\ref*{sec:compactpopulation}--\ref*{sm:numerics} give the operator derivation and energy integration. Figures~\ref*{fig:checks} and~\ref*{fig:moment} check numerical convergence and the reduction of the ordered moment on warming.

\section{Bond geometry and the two spin-wave branches}\label{sec:compactmodel}

The model combines exchange between neighbouring spins with a single-ion anisotropy on each site,
\begin{equation}
 H=J\sum_{\langle ij\rangle}\bm S_i\!\cdot\!\bm S_j
 +\sum_{\ell=A,B}\sum_{\langle\!\langle ij\rangle\!\rangle_\ell}
 J_{ij,\ell}\,\bm S_i\!\cdot\!\bm S_j
 +\sum_{\ell=A,B} K_\ell\sum_{i\in\ell}(S_i^z)^2,
 \qquad K_{A,B}=K\pm\dK .
 \label{sm:fullHamiltonian}
\end{equation}
Each bond enters once. In units of the nearest-neighbour spacing $a$, the first exchange sum follows $\bm\delta_r$ between sublattices and the second follows $\bm b_r$ within a sublattice,
\begin{align}
 (\bm\delta_1,\bm\delta_2,\bm\delta_3)
 &=\tfrac12\big[(\sqrt3,1),(-\sqrt3,1),(0,-2)\big],\nonumber\\
 (\bm b_1,\bm b_2,\bm b_3)
 &=\tfrac12\big[(-\sqrt3,3),(-\sqrt3,-3),(2\sqrt3,0)\big].
\end{align}
Along $\bm b_{1,2,3}$ the exchanges on $A$ are $(J_1,J_1-\dJ,J_1+\dJ)$, with the first two exchanged on $B$~\cite{SarkarAgarwal2026}. The reduced primitive vectors are $(\sqrt3,0)$ and $(\sqrt3/2,3/2)$, with cell area $A_c=3\sqrt3/2$. The reference values in meV are $J=12.4$, $J_1=-5.48$, $\dJ=0.8$ and $K=-0.3$, with $S=1$. The field and Dzyaloshinskii--Moriya interaction vanish.

At reduced wave vector $\bm\kappa=a\bm k$, the leading Holstein--Primakoff expansion about $S_A^z=+S$ and $S_B^z=-S$ gives
\begin{align}
 f_\ell&=2S\sum_r J_{r\ell}[\cos(\bm\kappa\cdot\bm b_r)-1],
 & C&=JS\sum_r e^{i\bm\kappa\cdot\bm\delta_r},\nonumber\\
 t&=3JS-2KS+(f_A+f_B)/2,
 & d&=(f_A-f_B)/2-2S\dK .
\end{align}
In the sector $(a_{\bm k},b^\dagger_{-\bm k})$, the bosonic dynamical matrix is $dI+\bigl(\begin{smallmatrix}t&C^*\\-C&-t\end{smallmatrix}\bigr)$. In the other sector $d$ changes sign and $C$ is conjugated. Thus the positive eigenvalues are
\begin{equation}
 \varepsilon_a=E_0+d,\qquad \varepsilon_b=E_0-d,\qquad
 E_0=\sqrt{t^2-|C|^2}.
\end{equation}
The moment signs are $q_a=-1$ and $q_b=+1$. Since $\dK$ enters each sector as a scalar independent of momentum, it shifts every mode by $2Sq_n\dK$ from its energy at $\dK=0$. The eigenvectors and band slopes $\bm u_n=\nabla_\kappa\varepsilon_n$ are independent of this shift. At $\Gamma$ both parent modes have energy 6.7082 meV. For $\dK=0.1$ meV their energies shift by $\mp0.2$ meV, giving a gap of 6.5082 meV.

\section{Bulk spin current and sheet polarization}\label{sec:compactpopulation}

For the four-component bosonic Hamiltonian $\mathcal H$, the velocity operator is $V_j=(a/\hbar)\partial_{\kappa_j}\mathcal H$. Its expectation in a positive-energy eigenvector of $\eta\mathcal H$, normalised with $\eta=\operatorname{diag}(1,1,-1,-1)$, gives $v_{nj}=au_{nj}/\hbar$~\cite{Colpa1978}. Within a conserved-spin sector the dipole operator is $(p_x,p_y)=(g\mu_Bq/c^2)(V_y,-V_x)$~\cite{To2025,SarkarAgarwal2026}.

The thermal drive $\bm E_T=-\nabla T/T$ changes the Bose occupation during the transport time $\tau_0 w_n$. Linearising the stationary population equation gives $\delta n_n=-\tau_0w_n\,\bm v_n\!\cdot\!\nabla T\,(\partial_T n_B)_{\varepsilon_n}$. At zero magnon chemical potential the occupation change and the resulting dipole density are
\begin{align}
 \delta n_n&=\tau_0w_n(\bm E_T\!\cdot\!\bm v_n)F_T(\varepsilon_n),
 &F_T(E)&=T(\partial_Tn_B)_E,\nonumber\\
 \bm P^{2D}&=\sum_{n=a,b}\int\!\frac{d^2k}{(2\pi)^2}\,
 \frac{g\mu_Bq_n}{c^2}(v_{ny},-v_{nx})\,\delta n_n .
 \label{eq:dipole_population}
\end{align}
In Eq.~(\ref{eq:dipole_population}) the velocity times the branch moment is precisely the flux of $z$ magnetic moment. Defining this sheet flux explicitly gives
\begin{equation*}
 \bm J^{\mu_z}=g\mu_B\sum_n\int_{\rm BZ}\!\frac{d^2k}{(2\pi)^2}\,
 q_n\bm v_n\delta n_n,\qquad \bm P^{2D}=c^{-2}\RT\bm J^{\mu_z}.
\end{equation*}
If each mode has $\mu_{nz}=\gamma s_{nz}$, the same signed gyromagnetic ratio $\gamma$ relates this flux to the current of $z$ spin angular momentum, $\bm J^{\mu_z}=\gamma\bm J_s^z$. Thus $c^2P_x^{2D}=J_y^{\mu_z}$, including after the odd subtraction in Eq.~(\ref{eq:odd}). Expressing the thermal coefficient per $-\nabla T$ rather than per $\ET$ introduces a factor $1/T$ and leaves every sign crossing unchanged.

The factor $a^2$ from the two velocities cancels the $a^{-2}$ from $d^2k=d^2\kappa/a^2$. Inserting energies in joules in the reduced tensor in Eq.~(\ref{eq:tensor}) gives $\bm P^{2D}$ in C/m. For a check in the full bosonic basis, define the field $\Psi=(a_{\bm k},b_{\bm k},a^\dagger_{-\bm k},b^\dagger_{-\bm k})^{\mathsf T}$ and its covariance $\mathsf C=\langle\Psi\Psi^\dagger\rangle$, so that the integrand for $P_i^{2D}$ is $\tfrac12\mathrm{Tr}(p_i\,\delta\mathsf C)$. Each hole carries the transport time of its positive-energy partner at $-\bm k$. Reversing the hole momentum gives the same contribution as the particle, cancelling the factor $1/2$. Section~\ref*{sm:numerics} tests the resulting expression.

For the clean interband contribution to $P_x/E_T^y$, the numerator $(p_x)_{nm}(V_y)_{mn}=(g\mu_Bq/c^2)|(V_y)_{nm}|^2$ is real. Its imaginary part therefore vanishes at each momentum. The remaining curvature and circulating-current terms are odd under $\bm k\to-\bm k$ because $\mathcal H(-\bm k)=\mathcal H(\bm k)^*$~\cite{Luttinger1964,Matsumoto2011}. Population drift gives the leading response. A current of electric dipoles instead uses the vertex $(p_x\eta V_i+V_i\eta p_x)/4$~\cite{SarkarAgarwal2026}. Since the dipole is generally not conserved, that current alone cannot determine the local polarization~\cite{Shi2006,Koyama2025}.

\section{Energy selection and the threshold for reversal}
\label{sm:spectrum}

For $h=2S\dK>0$, a positive time fixed to each mode gives the sign of $F_T(E+h)-F_T(E-h)<0$. For a common positive time profile evaluated at the shifted energy in both branches and both anisotropy assignments, let $G(E)=w(E)F_T(E)$ and $d\mu=d^2\kappa/(2\pi)^2$ on the Brillouin zone. For a unit drive direction $\bm e$, define the parent transport density $D_e(E)=\tfrac12\sum_n\int d\mu\,(\bm e\!\cdot\!\bm u_n)^2\delta(E-\varepsilon_{n0})$ and extend it by zero outside the parent band. Taking the half-difference between the two anisotropies and shifting the integration variable gives
\begin{align}
 K_e[w]&=\int dE\,D_e(E)[G(E+h)-G(E-h)]=\int dE\,w(E)B_e(E),\nonumber\\
 B_e(E)&=F_T(E)[D_e(E-h)-D_e(E+h)] .
 \label{eq:compact-spectrum}
\end{align}
The reference densities peak near 62.5 meV along $x$ and 65.8 meV along $y$ before falling to zero at the upper band edge [main-text Fig.~\Mainref{fig:spectral}(a)].

To isolate the role of the band edge, consider an ideal two-dimensional quadratic minimum extended to arbitrarily high energy. For a circular band with the normalization above its transport density is $D_e(E)=(E-\Delta_0)\Theta(E-\Delta_0)/(2\pi)$ for gap $\Delta_0$. This increasing function gives $B_e\leq0$ everywhere, preserving the sign for every positive lifetime with a convergent integral. Here $\Delta_0>h$ keeps both shifted bands gapped. For a finite lattice band, the two shifted copies of any nonzero transport density have equal integrated areas but different supports. Their difference must take both signs. The thermal factor $F_T>0$ preserves these signs and sets the cost of selecting the positive intervals.

The thermal cost of selecting the positive intervals can be determined before choosing a lifetime profile. Absorb the baseline time into $\tau_0$ and let $1\leq w(E)\leq R$. Define the positive and negative weights of $B_e$ by
\begin{equation}
 A_e^+=\int dE\,\max(B_e,0),\qquad
 A_e^-=\int dE\,\max(-B_e,0).
 \label{eq:masses}
\end{equation}
For $h>0$ in a propagating direction, $K_e[1]=A_e^+-A_e^-<0$. The most favourable assignment gives the longest time to energies with $B_e>0$ and the shortest to those with $B_e<0$. Exchanging the assignments gives the other extreme. Together they give
\begin{equation}
 A_e^+-R A_e^-\ \leq\ K_e[w]\ \leq\ R A_e^+-A_e^- .
 \label{eq:bounds}
\end{equation}
For $A_e^+>0$ the optimal contrast for a zero is $A_e^-/A_e^+$. No finite contrast suffices if $A_e^+=0$. The upper bound gives a zero at equality and permits a positive response only for $R>A_e^-/A_e^+$. Attainment allows any measurable common energy profile at a chosen temperature and direction. An energy profile constrained by a microscopic scattering law may require a larger contrast or may keep the response negative at every contrast. Smooth choices can approach the bounds if their energy variation is unrestricted. For the Gaussian $w=1+(R-1)b$, a zero instead requires $R=1-K_e[1]/K_e[b]$ with $K_e[b]>0$.

For comparison across power laws, Fig.~\ref{fig:lifetime}(b) displays $10^3 K_i/\overline L_i$. Its unsigned weight averages the two imbalances and adds both branches with positive signs,
\begin{equation}
 \overline L_i=\tfrac12\sum_n\int d\mu\,u_{ni}^2
 [G(\varepsilon_{n0}+h)+G(\varepsilon_{n0}-h)] .
\end{equation}
Figure~\Mainref{fig:spectral}(b) of the main text accumulates $H(E)=D_y(E)[G(E+h)-G(E-h)]$ up to each parent energy and divides by $\int dE\,|H(E)|$. At 80 K the full-band sum along $y$ is negative for exponents $r=6$ and $6.455825$ and positive for $r=8$.

\section{Numerical methods and checks on the ordered state}
\label{sm:numerics}
For smooth transport times, the Brillouin-zone integral is the average on a periodic $240\times240$ mesh divided by $A_c=3\sqrt3/2$. Repeating the sum on a $480\times480$ mesh and displacing the sampling points checks discretisation error. For the Gaussian window in Sec.~\ref{sm:spectrum}, separate unbinned sums for $w=1$ and $w=b$ determine $K_i(R)=K_i[1]+(R-1)K_i[b]$. Brent's method locates each zero in temperature at fixed $R=160$, with the window and all Hamiltonian parameters held fixed.

For the temperature--contrast map in main-text Fig.~\Mainref{fig:regimes}(a), the two coefficients are evaluated every 0.25 K from 60 to 140 K. For either $f=1$ or $b$, reflection symmetry gives $K_\theta[f]=K_x[f]\cos^2\theta+K_y[f]\sin^2\theta$. The colour is the signed sum $K_\theta[1]+(R-1)K_\theta[b]$ divided by the sum of the magnitudes of its two terms. At $R=160$ the angular boundary satisfies $\tan^2\theta_0=-K_x/K_y$ when the axes have opposite signs. Eight checks against direct four-component matrix sums on a $96^2$ mesh agree to within $5.7\times10^{-14}$ meV$^2$ in absolute value.

\begin{figure}[htbp]
 \centering
 \includegraphics[width=.75\linewidth]{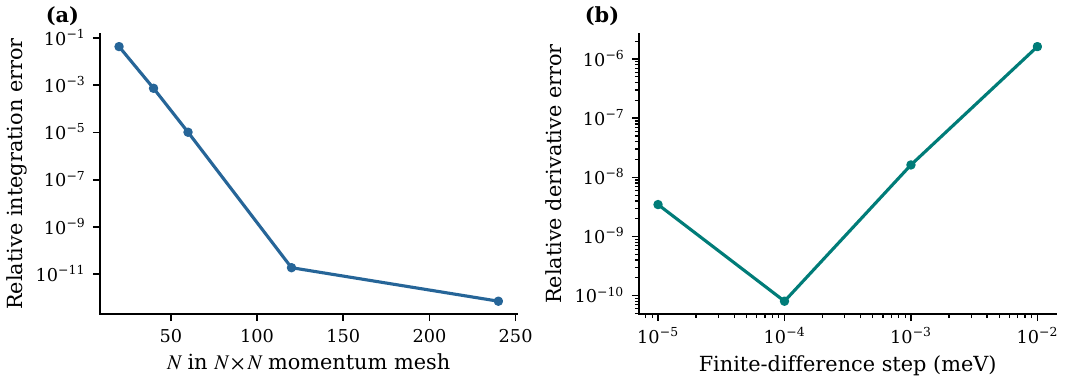}
 \caption{Numerical checks on the constant-time response. (a) The error in $\mathsf K_{yy}$ falls as the mesh approaches the $480^2$ reference. (b) A centred finite difference reproduces the analytical anisotropy derivative to a relative error below $10^{-9}$ at the optimal step size.}
 \label{fig:checks}
\end{figure}

At 80 K, $\dK=0.1$ meV and $\dJ=0.8$ meV, a constant time gives $\mathsf K_{yy}=-0.336114$ meV$^2$. Refinement from $240^2$ to $480^2$ changes this result by $7.2\times10^{-13}$ in relative terms [Fig.~\ref{fig:checks}(a)]. Panel (b) independently tests the analytical anisotropy derivative. A second implementation contracts the dipole operator with the full four-mode covariance matrix. The largest discrepancy in 54 relaxation-profile tests was $5.3\times10^{-15}$ relative to the unsigned branch weight. For 24 Gaussian tests on a $96^2$ mesh the maximum component difference was $2.51\times10^{-12}$ meV$^2$.

For the optimal contrast threshold, we sum both branches at a given energy before taking the positive and negative parts in Eq.~(\ref{eq:masses}). Each cell of the periodic momentum mesh is divided into two equal-area triangles. Within a triangle, both the parent energy and $u_{ni}^2$ are interpolated linearly from the three vertices. The contribution at a given energy is the integral of the interpolated $u_{ni}^2$ along the constant-energy segment, divided by the magnitude of the interpolated energy gradient. A second method integrates the band curvature over the shifted energy shell. Periodic integration by parts gives
\begin{equation}
 D_i(E-h)-D_i(E+h)=-\tfrac12\sum_n\int d\mu\,
 (\partial_{\kappa_i}^2\varepsilon_{n0})\,
 \mathbf 1_{\{E-h<\varepsilon_{n0}<E+h\}} .
 \label{eq:curvatureshell}
\end{equation}
We sample energy at bin midpoints, extend the spectrum by zero beyond its support, and apply the shifts before multiplying by $F_T$. With $h=0.2$ meV and a step of $0.0125$ meV, either shift is exactly 16 grid intervals. The $960^2$ triangle and $1440^2$ shell estimates, each evaluated at fractional mesh offsets $0$ and $0.37$, give a relative spread below $0.021\%$ across the six temperatures tested from 40 to 160 K.

The transport densities in main-text Fig.~\Mainref{fig:spectral}(a) use the same triangle integration on a $960^2$ momentum mesh at energy intervals of $0.025$ meV, with zero spectral broadening. Comparing against $480^2$ changes either density at any sampled energy by less than $0.081\%$ of its peak. The integrated densities agree with the corresponding direct velocity-squared sums within $3\times10^{-7}$ in relative terms on the finer mesh. Panel (b) uses the direct cumulative sums defined in Sec.~\ref{sm:spectrum}.

\begin{figure}[htbp]
 \centering
 \includegraphics[width=.75\linewidth]{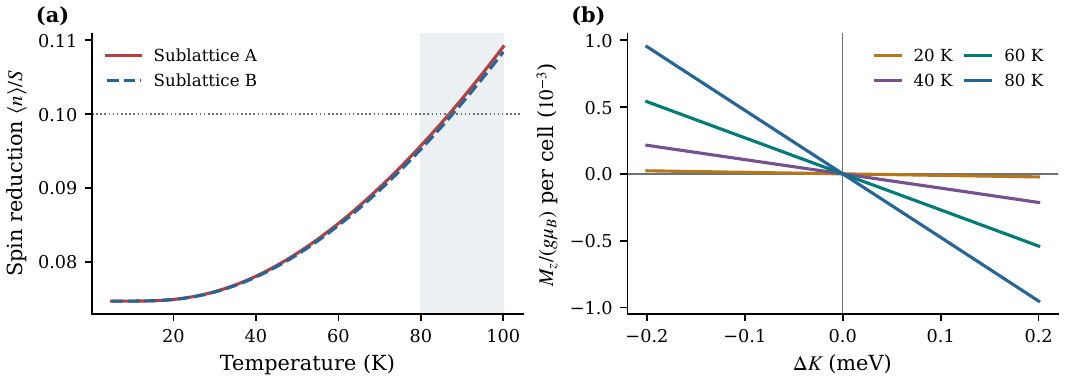}
 \caption{Thermal depletion of the ordered moments. (a) Each sublattice includes the same zero-point reduction. Thermal occupations raise both curves with temperature at $\dK=0.1$ meV. The dotted line marks $0.1S$, and shading identifies temperatures above 80 K. (b) Their small difference gives a net moment whose sign reverses when the site anisotropies are exchanged.}
 \label{fig:moment}
\end{figure}

Figure~\ref{fig:moment} uses the occupations $n_a$ and $n_b$ to test the ordered-state assumption. The spin reductions per site are $\delta S_A=\langle n_a+v_0^2(1+n_a+n_b)\rangle$ and $\delta S_B=\langle n_b+v_0^2(1+n_a+n_b)\rangle$. Here the brackets denote a Brillouin-zone average and $v_0^2=(t/E_0-1)/2$ is the squared hole amplitude of either positive-energy mode. Its zero-point contribution is equal on both sites and cancels in the moment per cell, $M_z/(g\mu_B)=\delta S_B-\delta S_A$. At 80 K the reductions are $0.09569S$ and $0.09521S$ for the reference parameters. At 120 K they reach $0.12515S$ and $0.12417S$, so the higher-temperature reversal assumes that the collinear order persists.

\section{Material parameters and the scale of the electric signal}\label{sec:materials}

Mn$_2$Mo$_3$O$_8$ supplies one requirement directly. Below about 41 K, neighbouring Mn$^{2+}$ moments order oppositely along $c$ in two distinct oxygen environments. Terahertz spectroscopy, torque measurements and electronic-structure calculations indicate that tetrahedral sites favour the basal plane while octahedral sites favour the $c$ axis~\cite{Szaller2020}. In the convention of Eq.~(\ref{eq:H}), the fitted anisotropies are $K_{\rm tet}=+0.006$ and $K_{\rm oct}=-0.015$ meV. At $S=5/2$ the measured-mode fit gives energies of 0.529 and 0.634 meV, separated by $2S|K_{\rm tet}-K_{\rm oct}|=0.105$ meV.

To predict transport in this oxide, the splitting must be combined with the velocities of its propagating modes. Neutron scattering gives a gap near 0.48 meV and two prominent branches reaching 5.4 and 6.8 meV near $K$~\cite{Liao2025}. The 76-meV window of the reference model lies well above the measured bands. A material calculation should include the four branches of the two-layer cell, identify long-lived modes within the measured band below 41 K, and interchange the fitted site anisotropies at fixed mean and exchange to isolate their contribution. Sixfold basal-plane symmetry requires the in-plane principal coefficients to coincide~\cite{Schilberth2026}. The two axes therefore share any thermal reversal allowed by the transport times. An angular reversal requires lower in-plane symmetry, as could be tested under uniaxial strain.

Figure~\Mainref{fig:mnps} of the main text uses the in-plane ($l=0$) neutron fit for MnPS$_3$, which orders near 78 K. The measured dispersion extends from a gap near 0.5 meV to about 11.5 meV at the zone boundary~\cite{Wildes1998}. With each bond counted once as $+J_m\bm S_i\cdot\bm S_j$, the first three exchange constants are $(J_1,J_2,J_3)=(1.54,0.14,0.36)$ meV. The fitted diagonal offset is $d=0.0086$ meV and $S=5/2$. For the dimensionless momentum $\bm\kappa=a\bm k$ and bond vectors of Sec.~\ref{sec:compactmodel}, the parent energy is $E_0=(A_{\bm\kappa}^2-|C_{\bm\kappa}|^2)^{1/2}$, with
\begin{equation}
\begin{aligned}
A_{\bm\kappa}&=3S(J_1+J_3)+d+2SJ_2\sum_{j=1}^3[\cos(\bm\kappa\cdot\bm b_j)-1],\\
C_{\bm\kappa}&=S\sum_{j=1}^3[J_1e^{i\bm\kappa\cdot\bm\delta_j}+J_3e^{-2i\bm\kappa\cdot\bm\delta_j}].
\end{aligned}
\end{equation}
The calculated band spans 0.495--11.40 meV. In the bulk parent the equivalent Mn sites give $\dK=0$. The imposed shifts of $\pm0.002$ meV correspond to a separation of 0.004 meV, below the 0.064-meV fine splitting reported at one zone-boundary point~\cite{Wildes2021}. A MnPS$_3$/MoSe$_2$ interface can make the Mn environments inequivalent, although the site-anisotropy difference would need to be established for the chosen stacking~\cite{Wrzos2026}.

For the profile-independent thresholds in main-text Table~II we exploit the in-plane symmetry of the neutron fit. The common diagonal transport density follows from the scalar weight $|\bm u|^2/2$ on the $\Gamma$--$M$--$K$ wedge (one twelfth of the zone). We divide each side into $N$ intervals to form $N^2$ equal-area triangles, interpolate the energy linearly on each triangle and weight its energy density by the mean of the three vertex weights. On a $0.00025$-meV grid, $D(E-h)-D(E+h)$ is evaluated including both partial band-edge intervals. Increasing $N$ from 1600 to 3200 changes $R^{\rm opt}$ by less than $0.011\%$ at all three temperatures. As a separate check, we evaluate Eq.~(\ref{eq:curvatureshell}) from the analytic band curvature on a full periodic $1440^2$ mesh, average its two diagonal components before taking positive and negative parts, and displace the mesh by either 0 or 0.37 grid intervals. With energy steps of 0.0005 and 0.00025 meV, the shell and refined wedge calculations both give 53.7, 14.0 and 10.5 at 20, 33 and 40 K, respectively, to the precision quoted. The resolved spectral difference changes sign near a final energy of 8.0595 meV. Integrating the velocity-weighted contours independently on either side of this zero and solving $A^-/A^+=20$ in temperature gives 27.72 K. The criterion in Sec.~\ref{sm:spectrum} then gives the earliest cancellation for this contrast on warming through the range in the main text.

For the trial Gaussian ($E_f=10$ meV, $\sigma=1$ meV), the threshold ratio falls from 75.8 at 20 K to 14.7 at 40 K. At $R=20$ the common in-plane coefficient changes from $-1.00\times10^{-3}$ to $+1.07\times10^{-3}$ meV$^2$ between these temperatures and vanishes at 32.7 K. Refining the mesh from $360^2$ to $720^2$ changes the two coefficients by less than $10^{-9}$ in relative terms. The harmonic spin reduction at the zero is $0.201S$.

For the window scan in main-text Fig.~\Mainref{fig:window}, we differentiate the fitted parent dispersion analytically and evaluate the integrals for $w=1$ and for the Gaussian $b(E)=\exp[-(E-E_f)^2/(2\sigma^2)]$ separately. At a given $T$, $E_f$ and $\sigma$, only $K[b]>0$ permits a finite Gaussian threshold, $R_{\rm G}=1-K[1]/K[b]$. The curves at 33 K use centre increments of 0.025 meV. The temperature map uses steps of 0.25 K in temperature and 0.025 meV in centre energy. To accelerate these smooth sums, each parent state's velocity-squared weight is distributed linearly over its two adjacent energy nodes, spaced by 0.0005 meV. We evaluate cancellation points independently using direct momentum sums and root finding. For the tested widths and centres, direct $360^2$ and displaced $720^2$ meshes agree to better than $10^{-8}$ in threshold ratio and $10^{-8}$ K in crossing temperature. Interpolation changes the checked ratios by less than $3.2\times10^{-6}$ and the crossing temperatures by less than $2.0\times10^{-6}$ K. For example, at 33 K, $\sigma=1$ meV and $R=20$, the coefficient is positive between $E_f=9.9621$ and $11.3160$ meV. These precision checks concern the model integrals. The neutron fit does not measure the assumed transport-time profile.

The odd coefficient compares two site-anisotropy assignments within the same collinear domain. For an interface, an application of this comparison requires independent evidence for opposite imbalances in two registries at comparable mean anisotropy, exchange and transport times. Constrained spin rotations with spin--orbit coupling can estimate the local anisotropies, whereas domain-sensitive second-harmonic microscopy can establish the domain orientation~\cite{Ni2021}. A spectroscopic linewidth constrains the decay of a mode. Inferring its transport time also requires the angular redistribution of the scattered velocity or independent transport data.

Consider a uniform sheet with a straight edge of length $L$ and outward normal $+x$. A temperature difference along $y$ drives a magnetic-moment flux $J_y^{\mu_z}$ along the edge and gives $Q_{\rm edge}=L P_x^{2D}=L J_y^{\mu_z}/c^2$. At fixed small end-to-end $|\Delta T|$, $|E_T^y|=|\Delta T|/(LT)$, so $L$ cancels. For the 20-K MnPS$_3$ example, $K_y=-1.00\times10^{-3}$ meV$^2$, $g=2$, $\tau_0=1$ ns and $|\Delta T|/T=0.01$ give $|Q_{\rm edge}|=4.8\times10^{-30}$ C, or $3.0\times10^{-11}$ elementary charges per sheet before screening or electrode coupling. Direct detection of this charge is unrealistic at the calculated scale.

The two reversals specify how to compare responses. Denote the charge on the same edge by $Q_{m,s}$, with registry $m=\pm$ and drive direction $s=\pm$. At equal temperature drops, the part odd in both is
\begin{equation}
 Q_{\mathrm{odd,odd}}=(Q_{+,+}-Q_{+,-}-Q_{-,+}+Q_{-,-})/4 .
\end{equation}
Other registry-dependent changes can also enter this combination. A spin detector can instead probe the thermal spin flux through an interface. The injected spin current and the detected voltage depend on the interface transmission and measurement geometry. In particular, inverse spin Hall conversion requires a component of spin polarization transverse to the injection direction~\cite{Feringa2022}. The reported transverse spin Nernst geometry in MnPS$_3$~\cite{Shiomi2017} addresses a different projection from the longitudinal bulk coefficient calculated here.

For comparison, in the common-time reference model at 80 K, $g=2$, $\tau_0=1$ ns and $E_T^y=10^4$ m$^{-1}$ give $P_x^{2D}=-1.60\times10^{-21}$ C/m. The equilibrium magnetic moment is $-9.50\times10^{-4}\mu_B$ per two-site cell (Fig.~\ref{fig:moment}). The latter depends on equilibrium occupations, whereas the transport response depends on their velocity-weighted drift. Multiplying all transport times by the same positive factor changes the magnitude of the drift and leaves the sign boundaries fixed. A change in the energy dependence of the time, in the dispersion, or in the ordered state can move those boundaries.

\section{Fixed-mode sign, angular response and exchange controls}\label{sm:controls}

For a common transport time at $\dK=0.1$ meV, $K_y$ changes from $-0.00978$ meV$^2$ at 20 K to $-0.33611$ meV$^2$ at 80 K. At 80 K the branches contribute $-7.22601$ and $+6.88989$ meV$^2$, so the net response is only 2.38\% of their summed magnitudes [main-text Fig.~\Mainref{fig:population}(c)]. Local contributions have both signs near $\Gamma$, but the band slopes vanish at $\Gamma$ itself.

The cancellation between opposite-moment branches suggests a general test for the sign. As $\dK$ increases, the thermal population of the lower, negative-moment branch increases, while that of the positive-moment branch decreases. Both changes lower the projected response if each mode retains its transport time. To include times that follow the shifted energies, differentiate Eq.~(\ref{eq:tensor}) at fixed momentum, temperature and relaxation law $w_n(\bm\kappa,E)$. Along a unit drive direction $\bm e$ this gives
\begin{equation}
 \bm e^{\mathsf T}\frac{\partial\KT}{\partial\dK}\bm e
 =2S\sum_n\bz (\bm e\!\cdot\!\bm u_n)^2
 \left.\frac{\partial(w_n F_T)}{\partial E}\right|_{\varepsilon_n} .
 \label{eq:sign}
\end{equation}
One factor $q_n$ comes from the dipole and the other from the energy shift. Their product is $+1$ for both branches, and the projected velocity enters as a square. Hence $K_e\leq0$ for $\dK>0$ if $w_nF_T$ decreases or stays constant throughout the sweep from $-\dK$ to $+\dK$. The inequality is strict if the decrease is strict for a finite region of propagating modes. The argument assumes positive excitation energies throughout the sweep and allows different positive transport times fixed to individual modes.

How fast can the time grow with energy while preserving this sign? Writing $x=E/(k_BT)>0$, the thermal factor obeys $d\ln F_T/d\ln E=1-x\coth(x/2)<0$. It still outweighs an increase of the transport time provided that
\begin{equation}
 \frac{\partial\ln w_n}{\partial\ln E}\leq x\coth(x/2)-1 ,
 \label{eq:slope}
\end{equation}
throughout the band and the sweep. A power law $w_n\propto E^r$ satisfies this sufficient condition for every $r\leq1$. If the condition fails over part of the band, the integrated weight of those modes determines whether a reversal occurs.

\begin{figure}[htbp]
\centering
\includegraphics[width=.82\linewidth]{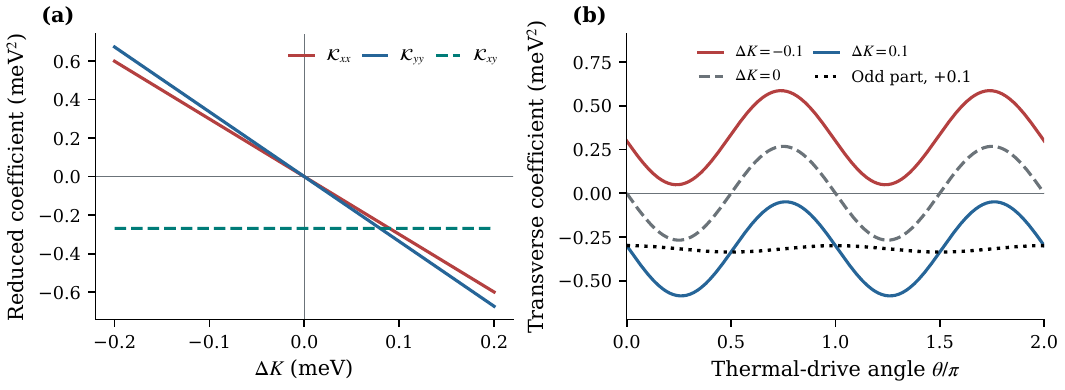}
\caption{Separating the anisotropy-odd polarization at 80 K for a common transport time. (a) Exchanging the site anisotropies reverses the diagonal coefficients and leaves the off-diagonal coefficient unchanged. (b) Total transverse response as the drive rotates from $+x$ towards $+y$. Solid curves correspond to $\dK=\pm0.1$ meV and the dashed curve to $\dK=0$. The dotted curve gives half the difference between the two opposite-imbalance responses. Its negative sign at every angle refers to the clockwise transverse axis.}
\label{fig:angle}
\end{figure}

To test whether a change of sign occurs, the anisotropy-odd signal must be isolated in each direction. For a common energy profile, reflection exchanges the branches upon reversing $\dK$ and changes the sign of their $x$ velocity. Accordingly, $\KT_{xx}$ and $\KT_{yy}$ are odd in $\dK$, whereas $\KT_{xy}$ is even [Fig.~\ref{fig:angle}(a)]. The full transverse coefficient at an angle $\theta$ from $+x$ contains the term $\KT_{xy}\sin 2\theta$. Taking half the difference at opposite imbalances cancels this term and leaves the angular projection $K_e=K_x\cos^2\theta+K_y\sin^2\theta$.

The subtraction matters in practice. At 80 K and $\dK=0.1$ meV the common-time value $\KT_{xy}=-0.26823$ meV$^2$ is comparable in magnitude to $K_x=-0.29915$ and $K_y=-0.33611$ meV$^2$. The total signal varies appreciably with angle even at equal anisotropies. The extracted odd response, shown by the dotted curve in Fig.~\ref{fig:angle}(b), stays negative throughout the rotation.

\begin{figure}[htbp]
\centering
\includegraphics[width=.82\linewidth]{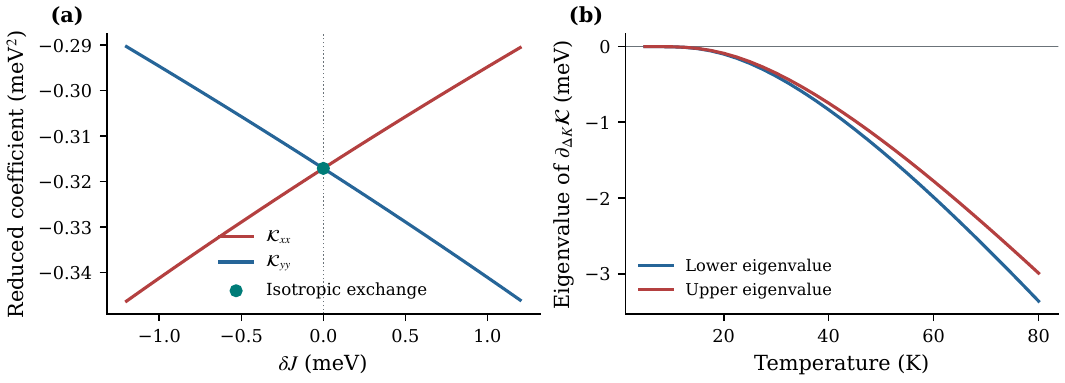}
\caption{Effect of directional exchange at a common transport time and $\dK=0.1$ meV. (a) At 80 K the two principal coefficients coincide for isotropic exchange ($\dJ=0$, dot). Directional exchange separates them. (b) At $\dJ=0.8$ meV the largest and smallest eigenvalues of $\partial\KT/\partial\dK$ are both negative. Increasing $\dK$ therefore lowers the projected coefficient along every drive direction at the temperatures shown.}
\label{fig:controls}
\end{figure}

Directional exchange explains why these two principal values differ. On setting $\dJ=0$ at 80 K, Fig.~\ref{fig:controls}(a) gives $K_x=K_y=-0.31710$ meV$^2$ and $\KT_{xy}=0$. A finite odd polarization survives, with equal magnitude for every drive direction. Restoring directional exchange separates the two principal values. Figure~\ref{fig:controls}(b) shows the largest and smallest directional slopes with respect to $\dK$. At the reference exchange they are $-2.99243$ and $-3.36223$ meV at 80 K. Both are negative throughout the plotted temperature range, as required by Eq.~(\ref{eq:sign}). Reversal therefore requires a further ingredient beyond directional exchange in the common-time model.

\section{Relaxation profiles and the two thermal crossings}\label{sm:profiles}

\begin{figure}[htbp]
\centering
\includegraphics[width=.77\linewidth]{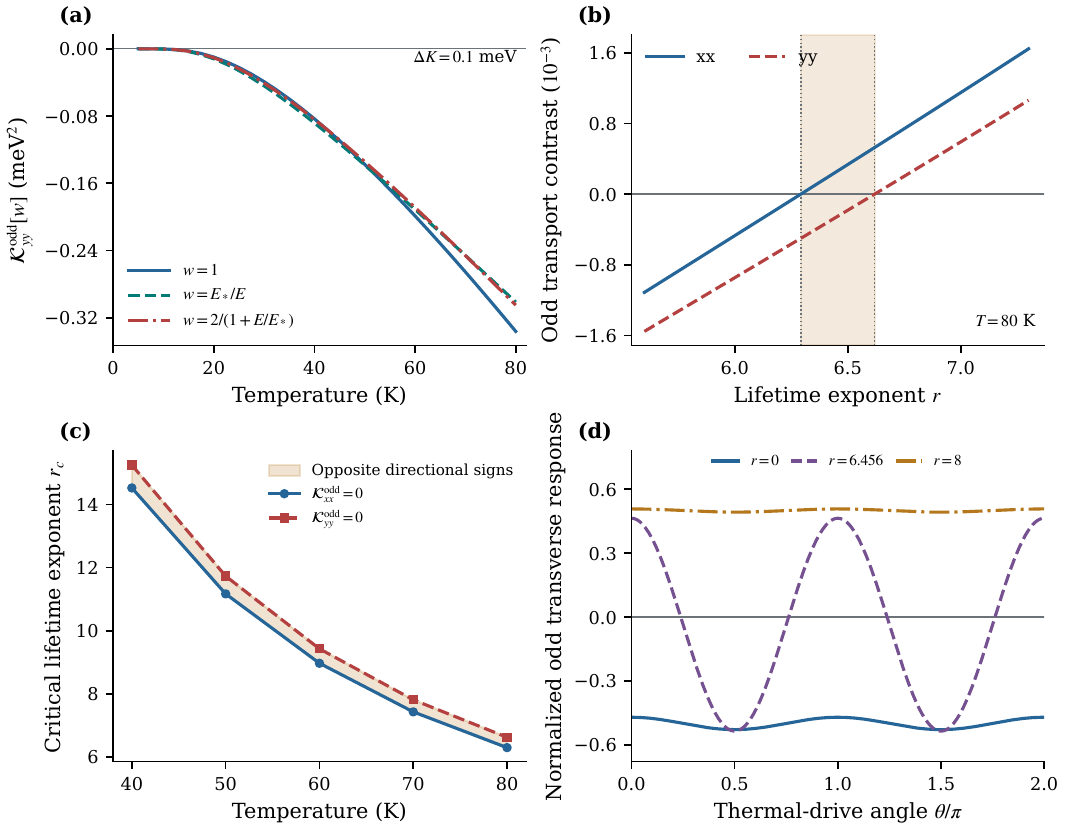}
\caption{How energy-dependent relaxation changes the sign at $\dK=0.1$ meV. (a) For a constant or decreasing transport time, $K_y$ stays negative on warming. (b) At 80 K a growing power law $w=(E/E_*)^r$ reverses $K_x$ before $K_y$. The ordinate is $10^3$ times the coefficient divided by the unsigned branch weight (Sec.~\ref{sm:spectrum}). (c) Between the crossing exponents (shading), the two axes have opposite signs. (d) An exponent inside this interval gives a change of sign on rotating the drive. Each angular curve is divided by its own $|K_x|+|K_y|$. Here $E_*=10$ meV.}
\label{fig:lifetime}
\end{figure}

A transport time that favours selected energies can reverse the fixed-time sign. Figure~\ref{fig:lifetime}(a) first compares three profiles with the same reference energy $E_*=10$ meV, namely $w=1$, $E_*/E$, and $2/(1+E/E_*)$. All have $w(E_*)=1$. A constant or decreasing time preserves the decrease of the thermal weight, and all three give a negative $K_y$ throughout the temperature sweep.

A time that grows sufficiently rapidly can favour the higher-energy modes. Figure~\ref{fig:lifetime}(b) tests $w=(E/E_*)^r$ at 80 K and $\dK=0.1$ meV. The $x$ coefficient reaches zero at $r_x=6.29265$ and the $y$ coefficient at $r_y=6.61900$, well above the range $r\leq1$ guaranteed by Eq.~(\ref{eq:slope}). Between the two crossings, $K_x>0$ and $K_y<0$. The positive normalisation used in the figure preserves both zeros.

The interval between the two exponents shifts to lower $r$ as the sample warms from 40 to 80 K [Fig.~\ref{fig:lifetime}(c)]. More high-energy magnons are now thermally occupied, so a weaker lifetime enhancement suffices. Figure~\ref{fig:lifetime}(d) follows a rotation at 80 K. The signs for $r=0$ and $r=8$ are negative and positive, respectively, at every angle. At the intermediate $r=6.455825$, rotation takes the signal through zero as predicted by the angular projection in Sec.~\ref{sm:controls}. When $\dJ=0$ the two crossings coincide at $r=6.44807$, closing the interval in which rotation can reverse the sign.

\begin{figure}[htbp]
\centering
\includegraphics[width=.74\linewidth]{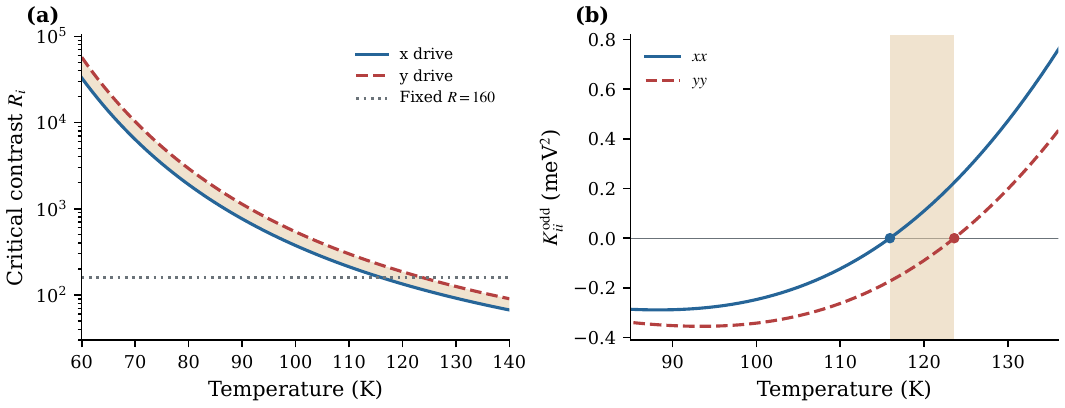}
\caption{Reversal on warming with a fixed window of long-lived magnons. The Gaussian has centre 76 meV and width 6 meV, with $\dK=0.1$ meV and $\dJ=0.8$ meV. (a) Peak-to-baseline time ratio at which each principal coefficient vanishes. The two axes have opposite signs in the shaded band. (b) Following the line $R=160$ in panel (a) gives an $x$ crossing at 115.9 K and a $y$ crossing at 123.6 K.}
\label{fig:bounded}
\end{figure}

Figure~\ref{fig:bounded}(a) gives the Gaussian threshold ratios along $x$ and $y$ as the system warms. They fall from 1905 and 2924 at 80 K to 134.1 and 185.9 at 120 K for $x$ and $y$, respectively. Each exceeds the corresponding optimum in main-text Table~\Mainref{tab:crit} because the Gaussian favours only one interval. Two controls isolate the roles of energy and direction (Sec.~\ref{sm:spectrum}). Moving the centre to 40 meV with the same width gives $K_i[b]<0$ on both axes at 80 and 120 K, leaving both responses negative for $R=160$. Keeping the centre at 76 meV and restoring isotropic exchange gives a common threshold of 152.67 at 120 K.

The line $R=160$ in Fig.~\ref{fig:bounded}(a) holds the entire profile fixed. At low temperature the magnons in the enhanced interval have too little population to reverse either coefficient. On warming, $K_x$ changes sign at 115.9 K, followed by $K_y$ at 123.6 K [Fig.~\ref{fig:bounded}(b)]. At 120 K the threshold along $45^\circ$ is 157.4, between the two axis thresholds [main-text Fig.~\Mainref{fig:regimes}(a)]. With $R=160$, $K_x=+0.10964$ and $K_y=-0.08951$ meV$^2$. At $\theta=47.9^\circ$ from $x$, the spin flux along the drive and the perpendicular polarization both vanish. A spin flux perpendicular to the drive remains. Its associated polarization along the drive has reduced coefficient $(K_y-K_x)\sin\theta\cos\theta=-0.0991$ meV$^2$ [main-text Fig.~\Mainref{fig:regimes}(b)].

The same directional reversal is possible at 80 K but requires stronger energy selection. With $R=2500$ and the same window, $K_x=+0.09348$ and $K_y=-0.04879$ meV$^2$. The higher ratio compensates for the smaller thermal population at 76 meV. A material test therefore requires a window inside the magnon band that can acquire sufficient population while the magnet remains ordered.

\FloatBarrier
%